\RequirePackage[T1]{fontenc}
\documentclass[lettersize,journal]{IEEEtran}
\usepackage{cite}
\usepackage{amsmath,amssymb}
\usepackage{graphicx}
\usepackage{color}
\usepackage{stfloats}
\usepackage[below]{placeins}
\usepackage[hyphens]{url}
\usepackage[hidelinks]{hyperref}
\usepackage{booktabs}
\usepackage{array}

\def\IEEEbibitemsep{0pt plus 0.3pt}
\hypersetup{
  pdftitle={DStyle: Reference-Guided Transfer of Real-World Acoustic Conditions for Robust Speech Processing},
  pdfauthor={Jinming Zhang, Haoyang Li, Wei Rao, Eng Siong Chng, Haizhou Li}
}

\newcommand{\fdgroup}[1]{\multicolumn{3}{c}{\textbf{#1}}}
\newcommand{\fdheader}[1]{\textbf{FD\textsubscript{#1}}}

\begin{document}
\title{DStyle: Reference-Guided Transfer of Real-World Acoustic Conditions for Robust Speech Processing}
\author{Jinming Zhang, Haoyang Li, Wei Rao, Eng Siong Chng, and Haizhou Li%
\thanks{Jinming Zhang and Haizhou Li are with The Chinese University of Hong Kong, Shenzhen, China, and Shenzhen Loop Area Institute, China (e-mail: pmhuan1212@gmail.com; haizhouli@cuhk.edu.cn).}%
\thanks{Haoyang Li, Wei Rao, and Eng Siong Chng are with Nanyang Technological University, Singapore (e-mail: li0078ng@e.ntu.edu.sg; wei.rao@ntu.edu.sg; aseschng@ntu.edu.sg).}}
\maketitle
\begin{abstract}
The deployment of robust speech processing systems in real-world environments is fundamentally hindered by the persistent domain mismatch between simulated training data and target acoustic conditions. While simulated corruptions offer scalable supervision, they fail to capture the complex, entangled acoustic characteristics of real-world recordings; conversely, real recordings lack the paired clean sources and task-specific labels required for supervised learning. We address this dilemma through a reference-guided transfer framework that leverages unlabeled target-domain recordings as acoustic exemplars. Given a labeled clean source utterance and a real reference recording, our framework generates a new utterance that preserves the source's linguistic content and speaker identity while faithfully adopting the reference's acoustic conditions—including noise, reverberation, channel coloration, and codec artifacts—thereby enabling label-preserving data construction for any downstream task. We realize this framework with DStyle, a reference-conditioned flow-matching Diffusion Transformer (DiT) that learns to transfer realistic acoustic conditions from synthetic triplets and generalizes to real-world references at deployment without retraining. Extensive experiments demonstrate that DStyle achieves superior acoustic fidelity over prior GAN-based baselines across VoiceBank-DEMAND, CHiME-4, and CHiME-7, as measured by Fréchet Distance (FD). Crucially, DStyle-generated data yields consistent performance improvements on three representative downstream tasks—speech enhancement, automatic speech recognition, and speaker verification—on CHiME-7, CHiME-4, and VOiCES, validating its efficacy as a practical and scalable solution for domain-adaptive speech modeling.

\end{abstract}

\begin{IEEEkeywords}
Acoustic condition transfer, data augmentation, domain adaptation, flow matching, robust speech processing.
\end{IEEEkeywords}

\section{Introduction}
Robust speech processing for real-world deployment is limited by persistent domain mismatch. Conventional signal-processing simulation applied to clean speech provides scalable training pairs and task labels, but its limited realism may fail to accurately reproduce the complex acoustic conditions, including recording distortions, of a real-world target domain. Although real-world target-domain recordings can often be collected readily, they usually lack paired clean counterparts, transcripts, speaker identities, or other task-specific annotations. The challenge is therefore to transfer useful supervision from a source corpus to a real target domain while preserving the target domain's acoustic characteristics.

We address this mismatch by using a real target-domain reference recording to specify how a new utterance should sound. Given a labeled clean source utterance, together with a reference recording that serves as the style reference, our goal is to generate a new utterance that preserves the linguistic content and speaker identity of the source utterance while matching the reference recording's acoustic conditions. These conditions may reflect background noise, reverberation, channel coloration, codec artifacts, clipping, and other real-world recording effects. Unlike conventional augmentation, which relies on predefined corruption rules, our formulation turns this reference recording into a source of transferable acoustic information.

This formulation has two practical consequences. First, it allows the transfer mechanism to be learned from synthetic triplets while real target-domain speech is used at deployment. Second, it enables task-specific data construction by preserving the linguistic content and speaker identity of the source utterance. For enhancement, the generated target-domain utterance is paired with its clean source utterance; for ASR and speaker verification, it inherits the source transcript or speaker label, respectively. More generally, the same approach applies to any task whose labels remain valid when only an utterance's acoustic conditions are changed. By conditioning on a real target-domain reference recording rather than applying a fixed corruption rule, this formulation aims to reduce domain mismatch by reproducing the acoustic characteristics of the target domain more faithfully.

To realize this formulation, we propose DStyle\footnote{\textbf{Audio demo}\enspace\url{https://jinming00.github.io/dstyle/}}, a reference-conditioned flow-matching \cite{lipman2023flowmatching} Diffusion Transformer (DiT) generator \cite{peebles2023dit}. DStyle is trained on synthetic degradation triplets to learn how to transfer acoustic conditions. At deployment, it takes a labeled clean source utterance and a real target-domain reference recording, preserving the linguistic content and speaker identity of the source utterance while transferring the reference recording's acoustic conditions. To represent both time-varying details and global properties of the reference recording, DStyle uses clean-content and style mel-spectrograms for local conditioning, together with frozen WavLM-based style embeddings \cite{chen2022wavlm} for global conditioning. Together, these conditioning mechanisms allow a single model to adapt its output to the acoustic characteristics of different target-domain reference recordings without retraining. The overall training and inference procedure is illustrated in Figure~\ref{fig:pipeline}.

Our experiments show two forms of utility. First, DStyle improves acoustic fidelity, measured by FD \cite{heusel2017fid}, compared with prior GAN-based clean-to-noisy transfer baselines \cite{maben2023ganspeechaugment,chen2023unagan} across VoiceBank-DEMAND, CHiME-4, and CHiME-7. Second, DStyle-generated data benefits three representative downstream tasks---speech enhancement, ASR, and speaker verification---on CHiME-7, CHiME-4, and VOiCES.

The main contributions are:
\begin{itemize}
    \item We formulate reference-guided transfer of real-world acoustic conditions as a label-preserving framework for addressing the mismatch between conventional training simulations and real deployment conditions. Within this framework, labeled clean source utterances provide task supervision, whereas real target-domain reference recordings specify the target acoustic conditions.
    \item We propose DStyle, a reference-conditioned flow-matching \cite{lipman2023flowmatching} DiT model \cite{peebles2023dit} that transfers acoustic conditions from real target-domain reference recordings while preserving the linguistic content and speaker identity of clean source utterances.
    \item We demonstrate that DStyle improves acoustic fidelity, measured by FD \cite{heusel2017fid}, and yields downstream gains on speech enhancement, ASR, and speaker verification.
\end{itemize}

\section{Related Work}
\subsection{Exemplar-Based Analogy and Style Transfer}
Our problem is conceptually related to neural style transfer and exemplar-guided domain translation. Classical neural style transfer transfers visual appearance from a style exemplar while preserving the content of a source image \cite{gatys2016style}, whereas unpaired image-to-image translation learns domain-level mappings without paired training examples \cite{zhu2017cyclegan}. More recently, exemplar-based audio texture manipulation has shown that a transformation can be specified by an example change, that is, a before-and-after pair defining how one audio texture should be edited into another \cite{cheng2025audiotextureanalogy}. These works motivate example-conditioned transformations. Our setting differs in that a real target-domain reference recording must transfer acoustic conditions while preserving the linguistic content and speaker identity of a clean source utterance for robust speech learning.

\subsection{Speech Generation, Editing, and Manipulation}
In speech and audio, related paradigms include voice conversion, text-to-audio generation, and audio editing. Voice conversion preserves linguistic content while changing speaker identity or speaking style, often under non-parallel or zero-shot settings \cite{kaneko2019cycleganvc,kaneko2021maskcycleganvc,liu2024seedvc,zhang2025vevo}. Text-to-audio systems generate audio from semantic prompts, with recent work spanning diffusion, consistency, and flow-style generators \cite{liu2023audioldm,liu2024audiolcm,li2025meanaudio}. Audio editing modifies an existing signal and is commonly guided by text or instructions that add, remove, replace, or inpaint acoustic events \cite{wang2023audit,jia2024audioeditor}. These paradigms provide controllable audio generation, but their desired transformation is typically specified by a target speaker identity, a speaking style, or a textual instruction.

DStyle instead uses a real target-domain reference recording to specify the desired acoustic conditions. Its objective is not speaker conversion, text-conditioned synthesis, or open-ended editing, but label-preserving target-domain data generation: the output must retain the linguistic content and speaker identity of the clean source utterance while adopting the reference recording's acoustic conditions.

\subsection{Robust Speech Learning and Target-Domain Data Simulation}
Robust speech systems often use rule-based simulation to construct paired clean-degraded data: a sampled recipe typically convolves clean speech with a room impulse response and mixes recorded noise at a chosen signal-to-noise ratio, optionally adding channel or codec effects. Retaining the clean utterance preserves its transcript and speaker label, but fidelity depends on manually chosen components and parameters and can miss the coupled effects in real recordings.

Real target-domain recordings, however, commonly lack paired clean counterparts and task annotations, so they cannot directly provide the aligned pairs required for supervised training. Learned clean-to-noisy simulation therefore combines unpaired clean speech with unlabeled target-domain recordings, including MaskCycleGAN-Augment and SpeechAttentionGAN \cite{maben2023ganspeechaugment}, UNA-GAN \cite{chen2023unagan}, and URSA-GAN \cite{wang2026ursagan}. Most learn a global clean-to-noisy mapping from a limited target corpus, often with separate mappings or condition encoders for different conditions. DStyle instead uses a single real reference recording to directly specify the condition at inference time, allowing one model to adapt to distinct references without target-domain-specific retraining.

\begin{figure*}[!t]
\centering
\includegraphics[width=\textwidth]{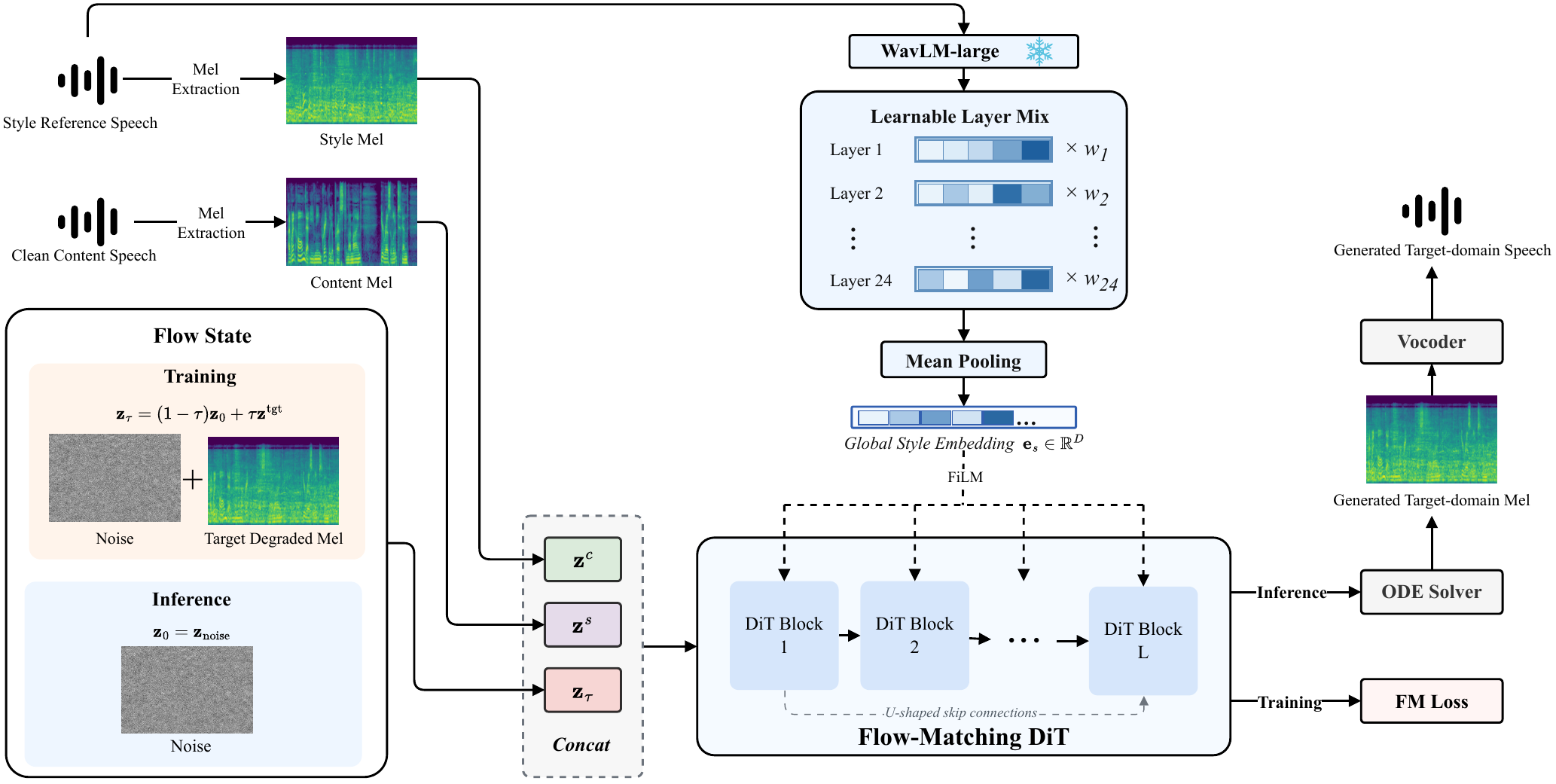}
\caption{Overview of DStyle. During training, the model predicts the flow toward a synthetically degraded target mel-spectrogram; at inference, it generates a target-domain mel-spectrogram conditioned on a clean source utterance and a real reference recording, which a pretrained vocoder converts to waveform speech.}
\label{fig:pipeline}
\end{figure*}
\section{Problem Formulation}
\label{sec:problem}
Let $\mathcal{D}_{\mathrm{src}}=\{(x_i^{c}, y_i)\}_{i=1}^{N}$ denote a source corpus of $N$ clean utterances with task supervision, where superscript $c$ denotes clean speech, $x_i^{c}$ provides linguistic content, and $y_i$ is the associated task supervision. Let $\mathcal{S}_{\mathrm{tgt}}=\{x_j^{s}\}_{j=1}^{M}$ denote a pool of $M$ target-domain reference recordings, where superscript $s$ denotes a style reference. The recordings in $\mathcal{S}_{\mathrm{tgt}}$ need not have clean counterparts or task annotations.

Given a clean source utterance $x_i^{c}$ and a target-domain reference recording $x_j^{s}$, reference-guided acoustic-condition transfer generates a target-domain utterance $\hat{x}_{ij}^{d}$, where superscript $d$ denotes generated target-domain speech:
\[
\hat{x}_{ij}^{d} = G(x_i^{c}, x_j^{s}),
\]
where $G$ denotes DStyle's reference-conditioned generator, such that $\hat{x}_{ij}^{d}$ preserves the linguistic content and speaker identity of $x_i^{c}$ while matching the acoustic conditions of $x_j^{s}$. The generated utterances form a label-preserving target-domain corpus
\[
\hat{\mathcal{D}}_{\mathrm{tgt}} = \{(\hat{x}_{ij}^{d}, y_i)\},
\]
where the source supervision $y_i$ remains valid because the transfer preserves the task-relevant content and speaker identity of $x_i^{c}$. For enhancement, $y_i=x_i^{c}$ is the paired clean target; for ASR, it is the transcript; and for speaker verification, it is the speaker identity.

\section{Method}
\label{sec:method}
\subsection{Training Triplet Construction}
\label{sec:triplet-construction}
To disentangle source content from acoustic conditions, we construct each training example from two different clean utterances. Given a clean source utterance $x^{c}$, we sample another clean utterance $\tilde{x}^{c}\neq x^{c}$ and a degradation recipe $\mathcal{D}_{r}$ indexed by $r$. We then construct a training triplet $(x^{c},x^{s},x^{t})$ by applying the same recipe to both utterances:
\[
x^{t}=\mathcal{D}_{r}(x^{c}), \qquad x^{s}=\mathcal{D}_{r}(\tilde{x}^{c}).
\]
Here, superscript $t$ denotes the training target and superscript $s$ denotes the style reference. The target $x^{t}$ is content-aligned with $x^{c}$: it retains the linguistic content and speaker identity of $x^{c}$ while carrying the degradation specified by $\mathcal{D}_{r}$. In contrast, $x^{s}$ is derived from a different utterance and thus shares the degradation condition with $x^{t}$ without sharing its linguistic content or speaker identity. Table~\ref{tab:training-triplet} summarizes these relationships.
\begin{table}[!tb]
\caption{Relationships among the training-triplet utterances.}
\label{tab:training-triplet}
\centering
{\small
\resizebox{\columnwidth}{!}{%
\begin{tabular}{@{}llll@{}}
\toprule
Signal & Role & Content / speaker source & Degradation \\
\midrule
$x^{c}$ & Content input & $x^{c}$ & Clean \\
$x^{s}$ & Style reference & $\tilde{x}^{c}\neq x^{c}$ & $\mathcal{D}_{r}$ \\
$x^{t}$ & Training target & $x^{c}$ & $\mathcal{D}_{r}$ \\
\bottomrule
\end{tabular}
}}
\end{table}

This construction requires the model to recover linguistic content and speaker identity from $x^{c}$, while inferring the acoustic condition to be transferred from $x^{s}$. For the following model description, we denote the corresponding mel-spectrograms by $z^{c}$, $z^{s}$, and $z^{\mathrm{tgt}}$.

\subsection{From Synthetic Triplets to Target-Domain References}
Synthetic triplets provide the paired supervision needed to train DStyle, but deployment requires no paired clean target-domain data. Although $x^{s}$ is a synthetically degraded reference during training, at deployment the target $x^{t}$ is absent and $x^{s}$ denotes a real target-domain reference recording. The model therefore receives only a labeled clean source utterance $x^{c}$ and a real reference recording. This transfer relies on the synthetic degradation family covering the relevant acoustic factors of the target domain, including noise, reverberation, channel response, and codec artifacts. Training across diverse sampled recipes encourages DStyle to learn reference-conditioned degradation transfer rather than a fixed clean-to-noisy mapping; consequently, a previously unseen real reference recording can specify the target condition directly at inference time.

\subsection{Reference-Conditioned Flow-Matching Generator}
As illustrated in Figure~\ref{fig:pipeline}, DStyle operates on the content mel-spectrogram $z^{c}$ and style mel-spectrogram $z^{s}$ defined above. At flow time $\tau$, the current state $z_{\tau}$, $z^{c}$, and $z^{s}$ are concatenated and passed to a DiT backbone \cite{peebles2023dit} with U-shaped skip connections, as in Seed-VC \cite{liu2024seedvc}. In parallel, a frozen WavLM encoder \cite{chen2022wavlm} summarizes the reference recording into a global style embedding. Given WavLM hidden-state sequences $H_{\ell}(x^{s})$ at layer $\ell$, we use a learned scalar mixture over layers, where $a$ contains learned layer-mixture logits and $\alpha=\operatorname{softmax}(a)$ gives the normalized weights, followed by temporal mean pooling and projection:
\[
\bar{H}^{s}=\sum_{\ell}\alpha_{\ell}H_{\ell}(x^{s}),
\qquad \alpha=\operatorname{softmax}(a),
\]
\[
e^{s}=\operatorname{Proj}\!\left(\operatorname{MeanPool}(\bar{H}^{s})\right).
\]
The resulting embedding modulates every DiT block through FiLM, where $h$ denotes the block activation and $\gamma(\cdot)$ and $\beta(\cdot)$ are learned scale and shift functions:
\[
h \leftarrow \gamma(e^{s}) \odot h + \beta(e^{s}).
\]
The model, parameterized by $\theta$, predicts the conditional flow field
\[
v_{\theta}(z_{\tau}, \tau; z^{c}, z^{s}, e^{s}).
\]
Here, the style mel-spectrogram captures time-varying acoustic information, while $e^{s}$ provides global style information through FiLM modulation.

\subsection{Flow-Matching Training and Inference}
During training, DStyle follows a linear probability path between Gaussian noise and the target degraded tensor:
\[
z_{\tau} = (1-\tau) z_{0} + \tau z^{\mathrm{tgt}}, \qquad z_{0}\sim \mathcal{N}(0,I), \quad \tau\sim \mathcal{U}(0,1).
\]
For this path, the target flow is $u^{\star}=z^{\mathrm{tgt}}-z_{0}$. We train the network with mean-squared error:
\[
\mathcal{L}_{\mathrm{fm}} = \mathbb{E}\left[\|v_{\theta}(z_{\tau}, \tau; z^{c}, z^{s}, e^{s}) - u^{\star}\|_{2}^{2}\right].
\]
At inference time, DStyle integrates the learned conditional flow field from Gaussian noise $z_{0}$ to obtain a generated target-domain spectral tensor $\hat{z}^{d}$, which a pretrained BigVGAN vocoder \cite{lee2023bigvgan} converts to waveform speech.
Using the notation from Section~\ref{sec:problem}, each source-reference pair $(x_i^{c},x_j^{s}) \in \mathcal{D}_{\mathrm{src}}\times\mathcal{S}_{\mathrm{tgt}}$ yields a generated waveform $\hat{x}_{ij}^{d}$ paired with its source label $y_i$, forming $\hat{\mathcal{D}}_{\mathrm{tgt}}$.

\section{Experimental Setup}
\subsection{Synthetic Training Corpus}
The DStyle generator is trained on a synthetic triplet corpus constructed from 200 hours of clean speech randomly sampled from Emilia \cite{he2024emilia}. We segment the speech into five-second examples at 24 kHz. Each triplet comprises a clean source utterance, a synthetically degraded style reference, and a synthetically degraded target utterance. The style reference and target are produced from different clean speech segments using the same sampled degradation recipe, following the triplet construction in Section~\ref{sec:triplet-construction}.

The degradation synthesizer covers background noise, reverberation, microphone and channel effects, bandwidth and dynamic-range limitations, codec artifacts, nonlinear effects, packet loss, and volume changes. Background noise is sampled from DEMAND \cite{thiemann2013demand}, ESC-50 \cite{piczak2015esc50}, MUSAN \cite{snyder2015musan}, WHAM! \cite{wichern2019wham}, NoiseX-92 \cite{varga1993noisex92}, FSD50K-derived noise \cite{fonseca2022fsd50k}, and DNS \cite{reddy2020dns}; room reverberation is sampled from the OpenSLR SLR26 and SLR28 impulse-response databases \cite{ko2017dataaugmentation}. We reserve 100 triplets for validation and use the remainder for training. Further details of the degradation synthesis chain are provided in the Technical Supplement.

\subsection{Evaluation Protocol}
\subsubsection{Evaluation Datasets and Tasks}
We evaluate acoustic-condition transfer quality on VoiceBank-DEMAND \cite{valentinibotinhao16_ssw}, CHiME-4 \cite{barker2015third}, and CHiME-7 \cite{leglaive2023chime}. The fidelity evaluation progresses from a controlled simulated setting (VoiceBank-DEMAND), to real CHiME-4 recordings with environment labels, and finally to CHiME-7, a real target domain with diverse acoustic conditions but no condition labels. For downstream task utility, we evaluate speech enhancement on the official CHiME-7 Task 2 UDASE test set, ASR on the CHiME-4 dev and test splits, and speaker verification on the VOiCES devkit.

\subsubsection{Metrics and Baselines}
We measure fidelity using Fr\'echet Distance (FD) \cite{heusel2017fid} between generated and real target-domain speech under multiple feature encoders: VGGish \cite{hershey2017cnn}, PANNs \cite{kong2020panns}, and PaSST \cite{koutini2021efficient}. We denote the resulting scores as FD-VGG, FD-PANNs, and FD-PaSST, respectively, and compare DStyle with the GAN-based augmentation methods MaskCycleGAN-Augment and SpeechAttentionGAN \cite{maben2023ganspeechaugment}, as well as UNA-GAN \cite{chen2023unagan}. In tables, we abbreviate the first two baselines as MaskCycleGAN and SpeechAttn.

For downstream task utility, we report DNSMOS for speech enhancement \cite{reddy2021dnsmos}, WER for automatic speech recognition, and EER/minDCF for speaker verification.

\begin{figure*}[!t]
\centering
\includegraphics[width=0.90\textwidth]{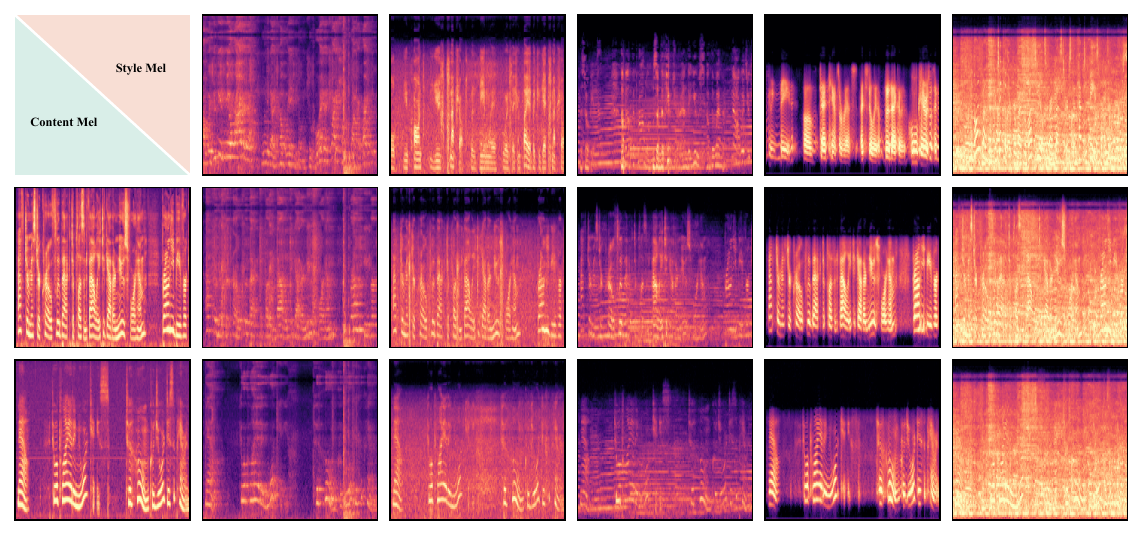}
\caption{Qualitative transfer of acoustic conditions. Top: target-domain reference recordings; left: clean source utterances. Each interior cell is a DStyle output, preserving source linguistic content and speaker identity while adopting the reference recording's acoustic conditions.}
\label{fig:qualitative_transfer}
\end{figure*}

\subsection{Fidelity Evaluation Setup}
\label{sec:fidelity-setup}
We compare DStyle with prior augmentation methods on four VoiceBank-DEMAND conditions and on real-world CHiME-4 and CHiME-7 recordings. Table~\ref{tab:dstyle-fidelity-setup} summarizes the DStyle configurations across the three fidelity settings.
\begin{table*}[!t]
\caption{DStyle configurations for fidelity evaluation. In every setting, the target recordings serve both as DStyle reference recordings and as the real target set for FD; source utterances are sampled from VoiceBank-DEMAND test-clean.}
\label{tab:dstyle-fidelity-setup}
\centering
{\small
\setlength{\tabcolsep}{2pt}
\begin{tabular}{@{}>{\centering\arraybackslash}m{0.18\textwidth}>{\centering\arraybackslash}m{0.31\textwidth}>{\centering\arraybackslash}m{0.27\textwidth}>{\centering\arraybackslash}m{0.18\textwidth}@{}}
\toprule
\textbf{Setting} & \textbf{DStyle Training} & \textbf{Target Recordings} & \textbf{Source at Inference} \\
\midrule
VoiceBank-DEMAND & 500 paired triplets/type;\newline 200h Emilia synthetic triplets (primary) & 500 noisy utterances per type & 500 test-clean utterances \\
\midrule
CHiME-4 & 200h Emilia synthetic triplets; zero-shot & 400 real noisy utterances per type & 400 test-clean utterances \\
\midrule
CHiME-7 & 200h Emilia synthetic triplets; zero-shot & 500 real noisy utterances & 500 test-clean utterances \\
\bottomrule
\end{tabular}}
\end{table*}

\noindent\textbf{VoiceBank-DEMAND protocol.} On VoiceBank-DEMAND, we evaluate all methods with 500 examples per type to enable a fair comparison. This setting compares models under a matched data budget; our primary DStyle configuration is trained once on the 200-hour Emilia synthetic triplet corpus and applied to target-domain reference recordings at inference time. For the GAN baselines, we sample 500 noisy utterances from the training noisy split and 500 unpaired clean utterances from the training clean split, with disjoint utterance IDs. For DStyle, each paired clean-noisy example supplies the clean source utterance $x^{c}$ and its aligned noisy target $x^{t}$, while a noisy utterance from a separate pair of the same type is selected as the style reference $x^{s}$. All methods generate 500 utterances from the test-clean split. We compare these outputs with the selected noisy utterances using FD.

\noindent\textbf{CHiME-4 protocol.} CHiME-4 provides only 400 real noisy training utterances for each environment---cafe (CAF), bus (BUS), pedestrian area (PED), and street junction (STR). We therefore use 400 rather than 500 examples per type. For the GAN baselines, these recordings serve as target-domain training data, while 400 VoiceBank-DEMAND clean training utterances serve as source-domain inputs.

\noindent\textbf{CHiME-7 protocol.} Unlike CHiME-4, CHiME-7 provides enough real noisy recordings to examine how UNA-GAN scales with more target-domain training data. Its target-domain pool has no condition labels. Each GAN baseline is therefore trained on all target-domain recordings pooled together, learning one clean-to-noisy mapping rather than separate mappings for individual conditions. We evaluate UNA-GAN with 500, 1000, and 2000 real noisy utterances, as shown in Table~\ref{tab:chime7_fd}. Although CHiME-4 includes simulated paired data, its real target-domain recordings lack clean counterparts; CHiME-7 likewise provides no paired clean counterparts. Thus, neither real target domain supplies the aligned degraded targets required for DStyle's flow-matching training, so DStyle cannot be trained directly on the real CHiME-4 or CHiME-7 recordings under this supervised objective. DStyle is therefore evaluated zero-shot using the model trained on the 200-hour Emilia synthetic triplet corpus, with CHiME recordings used only as reference recordings at inference time.

\noindent\textbf{Notation.} In Tables~\ref{tab:vbd_fd}, \ref{tab:chime4_fd}, and \ref{tab:chime7_fd}, a type denotes a VoiceBank-DEMAND noise type or a CHiME-4 environment. $n\times 1$ type denotes a separate model trained on $n$ examples for each type. $n\times K$ types denotes one model jointly trained on $n$ examples from each of $K$ types. The GAN baselines use only the former setting. DStyle also supports joint multi-type training, as shown by the $500\times 4$ types row in Table~\ref{tab:vbd_fd}.

\section{Experimental Results}
\subsection{Acoustic-Condition Fidelity}
Figure~\ref{fig:qualitative_transfer} qualitatively shows DStyle preserving the temporal structure of each source utterance while transferring reference-dependent acoustic characteristics.

\subsubsection{Controlled Simulation (VoiceBank-DEMAND)}
\begin{table*}[!t]
\caption{Acoustic-condition fidelity on VoiceBank-DEMAND in a controlled simulated setting. Each noise type reports FD-VGG / FD-PANNs / FD-PaSST; \textbf{lower is better}.}
\label{tab:vbd_fd}
\centering
{\small
\setlength{\tabcolsep}{1.5pt}
\resizebox{\textwidth}{!}{%
\begin{tabular}{lccccc cccccccccccccc}
\toprule
 & & & \fdgroup{Cafeteria} & \fdgroup{Kitchen} & \fdgroup{Babble} & \fdgroup{Meeting} & \fdgroup{Average} \\
\cmidrule(lr){4-6}\cmidrule(lr){7-9}\cmidrule(lr){10-12}\cmidrule(lr){13-15}\cmidrule(lr){16-18}
\textbf{System} & \textbf{Training data} & \textbf{\# Models} & \fdheader{VGG} & \fdheader{PANNs} & \fdheader{PaSST} & \fdheader{VGG} & \fdheader{PANNs} & \fdheader{PaSST} & \fdheader{VGG} & \fdheader{PANNs} & \fdheader{PaSST} & \fdheader{VGG} & \fdheader{PANNs} & \fdheader{PaSST} & \fdheader{VGG} & \fdheader{PANNs} & \fdheader{PaSST} \\
\midrule
MaskCycleGAN & 500 $\times$ 1 type & 4 & 7.49 & 18.16 & 685.74 & 7.99 & 11.84 & 540.85 & 3.70 & 8.96 & 537.48 & 4.34 & 7.94 & 545.21 & 5.88 & 11.73 & 577.32 \\
SpeechAttn. & 500 $\times$ 1 type & 4 & 7.16 & 10.86 & 557.47 & 7.37 & 10.25 & 515.06 & 9.59 & 12.78 & 538.40 & 5.75 & 6.42 & 534.74 & 7.47 & 10.08 & 536.42 \\
UNA-GAN & 500 $\times$ 1 type & 4 & 4.58 & 7.68 & 527.18 & 2.71 & 7.19 & 436.76 & 3.34 & 4.14 & 445.08 & 3.78 & 4.97 & 500.08 & 3.60 & 6.00 & 477.28 \\
DStyle & 500 $\times$ 1 type & 4 & 1.67 & 6.39 & 297.90 & 1.37 & 5.55 & 228.70 & 2.51 & 3.98 & 193.53 & 2.53 & 5.91 & 284.12 & 2.02 & 5.46 & 251.06 \\
DStyle & 500 $\times$ 4 types & 1 & 1.99 & 6.54 & 284.99 & 1.41 & 6.60 & 235.28 & 4.23 & 4.96 & 239.93 & 2.66 & 7.35 & 312.75 & 2.57 & 6.36 & 268.24 \\
DStyle & 200h Emilia & 1 & \textbf{0.88} & \textbf{2.61} & \textbf{94.03} & \textbf{0.53} & \textbf{2.06} & \textbf{70.68} & \textbf{1.35} & \textbf{1.33} & \textbf{115.97} & \textbf{0.90} & \textbf{3.25} & \textbf{101.37} & \textbf{0.92} & \textbf{2.31} & \textbf{95.51} \\
\bottomrule
\end{tabular}}}
\end{table*}
Table~\ref{tab:vbd_fd} shows three findings. First, under the matched small-scale budget, DStyle improves over UNA-GAN, especially on FD-VGG and FD-PaSST. Second, one DStyle model trained jointly on all four types ($500\times 4$ types) attains average FD comparable to four separately trained per-type DStyle models ($500\times 1$ type). It can therefore handle multiple types without training a separate model for each type. Third, the 200h Emilia model substantially improves FD across all encoders, showing the benefit of large-scale synthetic-triplet training for zero-shot transfer.

\subsubsection{Real-World Recordings with Environment Labels (CHiME-4)}
\begin{table*}[!t]
\caption{Acoustic-condition fidelity on real CHiME-4 recordings, reported by environment.}
\label{tab:chime4_fd}
\centering
{\small
\setlength{\tabcolsep}{1.5pt}
\resizebox{0.98\textwidth}{!}{%
\begin{tabular}{l*{17}{c}}
\toprule
 & & & \fdgroup{CAF} & \fdgroup{BUS} & \fdgroup{PED} & \fdgroup{STR} & \fdgroup{Average} \\
\cmidrule(lr){4-6}\cmidrule(lr){7-9}\cmidrule(lr){10-12}\cmidrule(lr){13-15}\cmidrule(lr){16-18}
\textbf{System} & \textbf{Training data} & \textbf{\# Models} & \fdheader{VGG} & \fdheader{PANNs} & \fdheader{PaSST} & \fdheader{VGG} & \fdheader{PANNs} & \fdheader{PaSST} & \fdheader{VGG} & \fdheader{PANNs} & \fdheader{PaSST} & \fdheader{VGG} & \fdheader{PANNs} & \fdheader{PaSST} & \fdheader{VGG} & \fdheader{PANNs} & \fdheader{PaSST} \\
\midrule
MaskCycleGAN & 400 $\times$ 1 type & 4 & 14.86 & 36.72 & 1018.54 & 8.43 & 27.31 & 667.46 & 19.28 & 53.50 & 1065.52 & 18.70 & 36.91 & 955.94 & 15.32 & 38.61 & 926.87 \\
SpeechAttn. & 400 $\times$ 1 type & 4 & 12.53 & 21.56 & 614.58 & 7.92 & 22.89 & 502.94 & 7.92 & 22.89 & 502.94 & 9.67 & 12.58 & 535.43 & 9.51 & 19.98 & 538.97 \\
UNA-GAN & 400 $\times$ 1 type & 4 & 5.18 & 17.33 & 552.63 & 5.03 & 16.34 & 479.31 & 6.05 & 15.67 & 471.17 & 4.04 & 12.73 & 467.02 & 5.08 & 15.52 & 492.53 \\
DStyle & 200h Emilia & 1 & \textbf{3.07} & \textbf{9.57} & \textbf{244.25} & \textbf{2.12} & \textbf{9.41} & \textbf{176.67} & \textbf{4.60} & \textbf{10.40} & \textbf{225.90} & \textbf{2.96} & \textbf{8.59} & \textbf{192.01} & \textbf{3.19} & \textbf{9.49} & \textbf{209.71} \\
\bottomrule
\end{tabular}}}
\end{table*}
Table~\ref{tab:chime4_fd} extends the evaluation to real CHiME-4 recordings, a more challenging setting with real-world recording effects. DStyle obtains the lowest FD under all three feature encoders across all four environments, consistently outperforming the GAN-based baselines.

\subsubsection{Label-Free Target Domain (CHiME-7)}
\begin{table}[!tb]
\caption{Acoustic-condition fidelity on CHiME-7.}
\label{tab:chime7_fd}
\centering
{\small
\resizebox{\columnwidth}{!}{%
\begin{tabular}{lccccc}
\toprule
\textbf{System} & \textbf{Training data} & \textbf{\# Models} & \fdheader{VGG} & \fdheader{PANNs} & \fdheader{PaSST} \\
\midrule
MaskCycleGAN & 500 samples & 1 & 20.41 & 62.33 & 1111.86 \\
SpeechAttn. & 500 samples & 1 & 13.43 & 36.91 & 715.64 \\
UNA-GAN & 500 samples & 1 & 7.41 & 27.11 & 473.40 \\
UNA-GAN & 1000 samples & 1 & 6.76 & 24.34 & 441.94 \\
UNA-GAN & 2000 samples & 1 & 7.59 & 26.05 & 468.53 \\
DStyle & 200h Emilia & 1 & \textbf{1.21} & \textbf{13.39} & \textbf{188.75} \\
\bottomrule
\end{tabular}}}
\end{table}
CHiME-7 further increases the difficulty by removing the environment labels available in CHiME-4 and containing diverse far-field recordings with highly variable acoustic conditions. This setting is difficult for the GAN baselines because they can learn only one clean-to-noisy mapping from the pooled data. A single mapping cannot cover the varied recording conditions, leading to substantially worse FD than DStyle in Table~\ref{tab:chime7_fd}. By conditioning directly on each target-domain reference recording, DStyle retains a consistent advantage. Moreover, UNA-GAN improves from 500 to 1000 target-domain training recordings, but its FD worsens at 2000 recordings, showing that simply scaling the target-domain data does not reliably overcome the limitations of the GAN-based mapping.

\subsection{Downstream Task Utility}
We next evaluate whether DStyle-generated data improves downstream speech enhancement, ASR, and speaker verification. The following downstream results also validate label preservation by showing that DStyle-generated data retains task-relevant clean targets, transcripts, and speaker labels.

\subsubsection{Speech Enhancement}
\begin{table}[!tb]
\caption{Speech enhancement evaluation on CHiME-7 Task 2 UDASE with DNSMOS. \textbf{Higher is better}.}
\label{tab:chime7_enhancement}
\centering
{\small
\resizebox{\columnwidth}{!}{%
\begin{tabular}{llccc}
\toprule
System & Fine-tuning Setup & SIG & BAK & OVRL \\
\midrule
Noisy input & - & 2.35 & 3.07 & 1.77 \\
NWPU and ByteAudio & - & 3.39 & 3.93 & 3.07 \\
SenSE & Released checkpoint & 3.28 & 3.78 & 2.93 \\
SenSE & DStyle-generated pairs & \textbf{3.56} & \textbf{4.10} & \textbf{3.31} \\
\bottomrule
\end{tabular}}}
\end{table}
We evaluate speech enhancement on CHiME-7 Task 2, unsupervised domain adaptation for conversational speech enhancement (UDASE) \cite{leglaive2023chime}. The in-domain CHiME-7 training data contains only real noisy conversational recordings without corresponding clean speech and therefore cannot directly supervise enhancement training. DStyle addresses this limitation by using the in-domain noisy recordings as target-domain references for data generation.

To construct DStyle training data for enhancement, we use LibriTTS train-clean-100 \cite{zen2019libritts} as the clean source-utterance pool and the CHiME-7 in-domain training recordings as target-domain reference recordings. DStyle then generates target-domain versions of the LibriTTS utterances that follow the CHiME-7 acoustic conditions while preserving the clean waveform as the enhancement target. We fine-tune the generative SenSE enhancement model \cite{li2025sense} on the resulting pairs of generated target-domain utterances and clean waveforms and evaluate on the official real CHiME-7 test set. The released SenSE checkpoint was trained on synthetic data constructed from approximately 22,000 hours of Emilia clean speech. NWPU-ByteAudio was the highest-scoring system in the CHiME-7 UDASE challenge \cite{zhang2023nwpubyteaudio} and also uses UNA-GAN to simulate in-domain noisy data.

Table~\ref{tab:chime7_enhancement} shows that DStyle fine-tuning improves all three DNSMOS scores. In particular, it raises OVRL from 2.93 for the released SenSE checkpoint to 3.31, exceeding the 3.07 OVRL of NWPU-ByteAudio. These results demonstrate the effectiveness of DStyle-generated training pairs for CHiME-7 speech enhancement.

\subsubsection{Automatic Speech Recognition}
\begin{table}[!tb]
\caption{WER (\%) on CHiME-4. \textbf{Lower is better}.}
\label{tab:chime4_asr}
\centering
{\small
\setlength{\tabcolsep}{2pt}
\resizebox{\columnwidth}{!}{%
\begin{tabular}{llcccc}
\toprule
System & Fine-tuning Setup & \shortstack{Test\\Real} & \shortstack{Test\\Simu} & \shortstack{Dev\\Real} & \shortstack{Dev\\Simu} \\
\midrule
Qwen3-ASR-0.6B & - & 6.23 & \textbf{8.67} & 4.04 & 5.98 \\
Qwen3-ASR-0.6B & CHiME-4 train set & 5.74 & 9.41 & 3.80 & 5.93 \\
Qwen3-ASR-0.6B & DStyle-generated + real data & \textbf{5.42} & 8.83 & \textbf{3.35} & \textbf{5.11} \\
\bottomrule
\end{tabular}}}
\end{table}
For automatic speech recognition (ASR) on CHiME-4, we fine-tune Qwen3-ASR-0.6B \cite{shi2026qwen3asr} with DStyle-generated data. We compare the official CHiME-4 training set with a DStyle-based training set. The official set combines 7{,}138 conventionally simulated utterances, generated by the CHiME-4 signal-processing simulation procedure \cite{barker2015third}, with 1{,}600 real utterances. This procedure applies conventional reverberation simulation to clean WSJ0 speech and adds recorded background noise. The DStyle-based set retains the same 1{,}600 real utterances but replaces only the conventionally simulated portion with 7{,}138 DStyle-generated utterances. Specifically, we feed exactly the same 7{,}138 clean source utterances (the clean side of the official conventionally simulated data) to DStyle as clean-source inputs, using the 1{,}600 real CHiME-4 utterances as target-domain reference recordings. This produces 7{,}138 DStyle-generated utterances. Thus, the DStyle-generated and conventionally simulated utterances share identical clean sources and transcripts; only the simulation method differs.

As shown in Table~\ref{tab:chime4_asr}, the DStyle-based training set outperforms the official CHiME-4 training set on all four evaluation splits. Since the two training sets share the same real utterances, these gains reflect the difference between conventional signal-processing simulation and DStyle-generated target-domain data. The conventional procedure combines predefined reverberation simulation with recorded background noise, whereas DStyle conditions generation on real target-domain reference recordings and can therefore transfer their combined acoustic characteristics. The gains thus suggest that DStyle-generated data provides a closer match to the target domain than the conventional simulation procedure.

\subsubsection{Speaker Verification}
We use the VOiCES devkit \cite{richey2018voices}, which contains far-field noisy speech recorded in real rooms. It provides 12{,}800 training utterances from 200 speakers and 6{,}400 test utterances from 100 speakers.

We fine-tune an ECAPA-TDNN model \cite{desplanques2020ecapa} implemented in SpeechBrain \cite{ravanelli2021speechbrain} on VOiCES-derived training manifests. From the test utterances, we construct 10{,}000 balanced evaluation trials comprising 5{,}000 target trials and 5{,}000 nontarget trials. Although VOiCES provides speaker metadata, DStyle uses the recordings solely as target-domain reference recordings rather than providing their speaker labels as conditions. For DStyle augmentation, a clean VOiCES source utterance provides the source linguistic content and speaker identity, while a different-speaker noisy VOiCES recording serves as the target-domain reference recording, yielding 12{,}800 generated training utterances with preserved source speaker labels. We compare three settings: the pretrained ECAPA baseline, ECAPA fine-tuned on DStyle-generated VOiCES training audio, and ECAPA fine-tuned on the original far-field VOiCES training recordings.

\begin{table}[!tb]
\caption{Speaker verification on VOiCES far-field data. \textbf{Lower is better}.}
\label{tab:voices_sv}
\centering
{\small
\resizebox{\columnwidth}{!}{%
\begin{tabular}{llcc}
\toprule
System & Fine-tuning Setup & EER (\%) & minDCF \\
\midrule
ECAPA-TDNN & - & 5.98 & 0.4448 \\
ECAPA-TDNN & VOiCES train set & \textbf{4.16} & \textbf{0.3064} \\
ECAPA-TDNN & DStyle-generated VOiCES & 4.50 & 0.3430 \\
\bottomrule
\end{tabular}}}
\end{table}

As shown in Table~\ref{tab:voices_sv}, DStyle augmentation improves both EER and minDCF relative to the pretrained baseline, suggesting that DStyle-generated data retains useful speaker-identity information. The remaining gap to fine-tuning on real far-field VOiCES audio (4.16\% EER and 0.3064 minDCF) also highlights room to improve the fidelity of transferred acoustic conditions and the preservation of source speaker identity.

\section{Conclusion and Limitations}
We introduced DStyle, a reference-conditioned flow-matching DiT for label-preserving target-domain data generation. Trained on synthetic degradation triplets, DStyle uses a real target-domain reference recording at deployment to transfer its acoustic conditions to a labeled clean source utterance while retaining the source's linguistic content and speaker identity. Across VoiceBank-DEMAND, CHiME-4, and CHiME-7, DStyle improves FD over GAN-based transfer baselines, and its generated data improves speech enhancement, ASR, and speaker verification. These results show that real target-domain recordings can provide useful acoustic supervision even without clean counterparts or task annotations. A limitation of DStyle stems from its mel-spectrogram representation. The phase of the vocoder-generated waveform is therefore not constrained to correspond to that of the clean source waveform. Consequently, the generated noisy-clean pairs may not preserve the phase relationship required by enhancement methods that explicitly model phase or complex spectra.

\FloatBarrier
\bibliographystyle{IEEEtran}
\bibliography{references}

@inproceedings{valentinibotinhao16_ssw,
  title     = {{Investigating RNN-based speech enhancement methods for noise-robust Text-to-Speech}},
  author    = {Cassia Valentini-Botinhao and Xin Wang and Shinji Takaki and Junichi Yamagishi},
  year      = {2016},
  booktitle = {{9th ISCA Workshop on Speech Synthesis Workshop (SSW 9)}},
  pages     = {146--152},
  doi       = {10.21437/SSW.2016-24},
}

@inproceedings{he2024emilia,
  title={Emilia: An Extensive, Multilingual, and Diverse Speech Dataset for Large-Scale Speech Generation},
  author={He, Haorui and Shang, Zengqiang and Wang, Chaoren and Li, Xuyuan and Gu, Yicheng and Hua, Hua and Liu, Liwei and Yang, Chen and Li, Jiaqi and Shi, Peiyang and others},
  booktitle={2024 IEEE Spoken Language Technology Workshop (SLT)},
  pages={885--890},
  year={2024},
  organization={IEEE}
}

@inproceedings{barker2015third,
  title={The Third {CHiME} Speech Separation and Recognition Challenge: Dataset, Task and Baselines},
  author={Barker, Jon and Marxer, Ricard and Vincent, Emmanuel and Watanabe, Shinji},
  booktitle={2015 IEEE Workshop on Automatic Speech Recognition and Understanding (ASRU)},
  pages={504--511},
  year={2015},
  organization={IEEE}
}

@inproceedings{leglaive2023chime,
  title={The {CHiME}-7 {UDASE} Task: Unsupervised Domain Adaptation for Conversational Speech Enhancement},
  author={Leglaive, Simon and Borne, L{\'e}onie and Tzinis, Efthymios and Sadeghi, Mostafa and Fraticelli, Matthieu and Wisdom, Scott and Pariente, Manuel and Pressnitzer, Daniel and Hershey, John R.},
  booktitle={7th International Workshop on Speech Processing in Everyday Environments (CHiME 2023)},
  pages={7--12},
  year={2023},
  doi={10.21437/CHiME.2023-2}
}

@article{chen2022wavlm,
  title={WavLM: Large-Scale Self-Supervised Pre-Training for Full Stack Speech Processing},
  author={Chen, Sanyuan and Wang, Chengyi and Chen, Zhengyang and Wu, Yu and Liu, Shujie and Chen, Zhuo and Li, Jinyu and Kanda, Naoyuki and Yoshioka, Takuya and Xiao, Xiong and others},
  journal={IEEE Journal of Selected Topics in Signal Processing},
  volume={16},
  number={6},
  pages={1505--1518},
  year={2022},
  publisher={IEEE}
}

@inproceedings{lipman2023flowmatching,
  title={Flow Matching for Generative Modeling},
  author={Lipman, Yaron and Chen, Ricky TQ and Ben-Hamu, Heli and Nickel, Maximilian and Le, Matt},
  booktitle={ICLR},
  year={2023}
}

@inproceedings{peebles2023dit,
  title={Scalable Diffusion Models with Transformers},
  author={Peebles, William and Xie, Saining},
  booktitle={ICCV},
  year={2023}
}

@article{kong2020panns,
  title={PANNs: Large-Scale Pretrained Audio Neural Networks for Audio Pattern Recognition},
  author={Kong, Qiuqiang and Cao, Yin and Iqbal, Turab and Wang, Yuxuan and Wang, Wenwu and Plumbley, Mark D.},
  journal={IEEE/ACM Transactions on Audio, Speech, and Language Processing},
  volume={28},
  pages={2880--2894},
  year={2020},
  publisher={IEEE}
}

@inproceedings{koutini2021efficient,
  title={Efficient Training of Audio Transformers with Patchout},
  author={Koutini, Khaled and Schl{\"u}ter, Jan and Eghbal-Zadeh, Hamid and Widmer, Gerhard},
  booktitle={Interspeech},
  pages={2753--2757},
  year={2022},
  doi={10.21437/Interspeech.2022-227}
}

@inproceedings{reddy2021dnsmos,
  title={DNSMOS: A Non-Intrusive Perceptual Objective Speech Quality Metric to Evaluate Noise Suppressors},
  author={Reddy, Chandan KA and Gopal, Vishak and Cutler, Ross},
  booktitle={ICASSP 2021--2021 IEEE International Conference on Acoustics, Speech and Signal Processing (ICASSP)},
  pages={6493--6497},
  year={2021},
  organization={IEEE}
}

@inproceedings{desplanques2020ecapa,
  title={ECAPA-TDNN: Emphasized Channel Attention, Propagation and Aggregation in TDNN Based Speaker Verification},
  author={Desplanques, Brecht and Thienpondt, Jenthe and Demuynck, Kris},
  booktitle={Interspeech},
  year={2020}
}

@inproceedings{heusel2017fid,
  title={GANs Trained by a Two Time-Scale Update Rule Converge to a Local Nash Equilibrium},
  author={Heusel, Martin and Ramsauer, Hubert and Unterthiner, Thomas and Nessler, Bernhard and Hochreiter, Sepp},
  booktitle={Advances in Neural Information Processing Systems},
  volume={30},
  year={2017}
}

@inproceedings{hershey2017cnn,
  title={{CNN} Architectures for Large-Scale Audio Classification},
  author={Hershey, Shawn and Chaudhuri, Sourish and Ellis, Daniel P. W. and Gemmeke, Jort F. and Jansen, Aren and Moore, R. Channing and Plakal, Manoj and Platt, Devin and Saurous, Rif A. and Seybold, Bryan and Slaney, Malcolm and Weiss, Ron J. and Wilson, Kevin},
  booktitle={ICASSP},
  year={2017}
}

@inproceedings{zen2019libritts,
  title={{LibriTTS}: A Corpus Derived from {LibriSpeech} for Text-to-Speech},
  author={Zen, Heiga and Dang, Viet and Clark, Rob and Zhang, Yu and Weiss, Ron J. and Jia, Ye and Chen, Zhifeng and Wu, Yonghui},
  booktitle={Interspeech},
  year={2019}
}

@inproceedings{richey2018voices,
  title={{VOiCES} Obscured in Complex Environmental Settings},
  author={Richey, Colleen and Barrios, Mario A. and Armstrong, Zebulon and Bartels, Riley and Franco, Horacio and Graciarena, Martin and Lawson, Aaron and Morris, Aaron and Sturim, Douglas and Sproat, Richard and van Hout, Jolene and Williams, Christopher},
  booktitle={Interspeech},
  year={2018}
}

@inproceedings{ravanelli2021speechbrain,
  title={{SpeechBrain}: A General-Purpose Speech Toolkit},
  author={Ravanelli, Mirco and Parcollet, Titouan and Plantinga, Peter and Rouhe, Aku and Cornell, Samuele and Lugosch, Loren and Subakan, Cem and Dawalatabad, Nauman and Heba, Abdelwahab and Zhong, Jianyuan and others},
  booktitle={arXiv preprint arXiv:2106.04624},
  year={2021}
}

@inproceedings{li2025sense,
  title={{SenSE}: Semantic-Aware High-Fidelity Universal Speech Enhancement},
  author={Li, Xingchen and Xie, Hanke and Wang, Ziqian and Zhang, Zihan and Xiao, Longshuai and Xie, Lei},
  booktitle={2026 IEEE International Conference on Multimedia and Expo (ICME)},
  year={2026},
  note={Accepted}
}

@inproceedings{zhang2023nwpubyteaudio,
  title={The {NWPU-ByteAudio} System for {CHiME}-7 Task 2 {UDASE} Challenge},
  author={Zhang, Zihan and Han, Runduo and Wang, Ziqian and Xia, Xianjun and Xiao, Yijian and Xie, Lei},
  booktitle={7th International Workshop on Speech Processing in Everyday Environments (CHiME 2023)},
  pages={19--22},
  year={2023},
  doi={10.21437/CHiME.2023-4}
}

@article{shi2026qwen3asr,
  title={{Qwen3-ASR} Technical Report},
  author={Shi, Xian and Wang, Xiong and Guo, Zhifang and Wang, Yongqi and Zhang, Pei and Zhang, Xinyu and Guo, Zishan and Hao, Hongkun and Xi, Yu and Yang, Baosong and Xu, Jin and Zhou, Jingren and Lin, Junyang},
  journal={arXiv preprint arXiv:2601.21337},
  year={2026}
}

@inproceedings{cheng2025audiotextureanalogy,
  title={Audio Texture Manipulation by Exemplar-Based Analogy},
  author={Cheng, Kan Jen and Li, Tingle and Anumanchipalli, Gopala},
  booktitle={ICASSP 2025--2025 IEEE International Conference on Acoustics, Speech and Signal Processing (ICASSP)},
  year={2025},
  doi={10.1109/ICASSP49660.2025.10890704}
}

@inproceedings{gatys2016style,
  title={Image Style Transfer Using Convolutional Neural Networks},
  author={Gatys, Leon A. and Ecker, Alexander S. and Bethge, Matthias},
  booktitle={CVPR},
  year={2016}
}

@inproceedings{zhu2017cyclegan,
  title={Unpaired Image-to-Image Translation Using Cycle-Consistent Adversarial Networks},
  author={Zhu, Jun-Yan and Park, Taesung and Isola, Phillip and Efros, Alexei A.},
  booktitle={Proceedings of the IEEE International Conference on Computer Vision},
  pages={2242--2251},
  year={2017},
  doi={10.1109/ICCV.2017.244}
}

@inproceedings{maben2023ganspeechaugment,
  title={Study of Generative Adversarial Networks for Noisy Speech Simulation from Clean Speech},
  author={Maben, Leander Melroy and Guo, Zixun and Chen, Chen and Chudiwal, Utkarsh and Siong, Chng Eng},
  booktitle={2023 Asia Pacific Signal and Information Processing Association Annual Summit and Conference},
  pages={1143--1149},
  year={2023},
  doi={10.1109/APSIPAASC58517.2023.10317366}
}

@inproceedings{chen2023unagan,
  title={Unsupervised Noise Adaptation Using Data Simulation},
  author={Chen, Chen and Hu, Yuchen and Zou, Heqing and Sun, Linhui and Chng, Eng Siong},
  booktitle={ICASSP},
  year={2023},
  doi={10.1109/ICASSP49357.2023.10095441}
}

@article{wang2026ursagan,
  title={Universal Robust Speech Adaptation for Cross-Domain Speech Recognition and Enhancement},
  author={Wang, Chien-Chun and Lee, Hung-Shin and Wang, Hsin-Min and Chen, Berlin},
  journal={IEEE/ACM TASLP},
  volume={34},
  pages={1229--1242},
  year={2026},
  doi={10.1109/TASLPRO.2026.3662458}
}

@inproceedings{lee2023bigvgan,
  title={Big{VGAN}: A Universal Neural Vocoder with Large-Scale Training},
  author={Lee, Sang-gil and Ping, Wei and Ginsburg, Boris and Catanzaro, Bryan and Yoon, Sungroh},
  booktitle={ICLR},
  year={2023},
  url={https://arxiv.org/abs/2206.04658}
}

@inproceedings{kaneko2021maskcycleganvc,
  title={MaskCycleGAN-VC: Learning Non-Parallel Voice Conversion with Filling in Frames},
  author={Kaneko, Takuhiro and Kameoka, Hirokazu and Tanaka, Kou and Hojo, Nobukatsu},
  booktitle={ICASSP},
  pages={5919--5923},
  year={2021},
  doi={10.1109/ICASSP39728.2021.9414851}
}

@inproceedings{liu2023audioldm,
  title={AudioLDM: Text-to-Audio Generation with Latent Diffusion Models},
  author={Liu, Haohe and Chen, Zehua and Yuan, Yi and Mei, Xinhao and Liu, Xubo and Mandic, Danilo and Wang, Wenwu and Plumbley, Mark D.},
  booktitle={Proceedings of the 40th International Conference on Machine Learning},
  pages={21450--21474},
  year={2023}
}

@inproceedings{liu2024audiolcm,
  title={AudioLCM: Efficient and High-Quality Text-to-Audio Generation with Minimal Inference Steps},
  author={Liu, Huadai and Huang, Rongjie and Liu, Yang and Cao, Hengyuan and Wang, Jialei and Cheng, Xize and Zheng, Siqi and Zhao, Zhou},
  booktitle={Proceedings of the 32nd ACM International Conference on Multimedia},
  pages={7008--7017},
  year={2024},
  doi={10.1145/3664647.3681072}
}

@inproceedings{li2025meanaudio,
  title={MeanAudio: Fast and Faithful Text-to-Audio Generation with Mean Flows},
  author={Li, Xiquan and Liu, Junxi and Liang, Yuzhe and Niu, Zhikang and Chen, Wenxi and Chen, Xie},
  booktitle={Proceedings of the 64th Annual Meeting of the Association for Computational Linguistics (Volume 1: Long Papers)},
  pages={14378--14393},
  year={2026},
  doi={10.18653/v1/2026.acl-long.654}
}

@inproceedings{wang2023audit,
  title={{AUDIT}: Audio Editing by Following Instructions with Latent Diffusion Models},
  author={Wang, Yu and Ju, Zeqian and Tan, Xu and He, Lei and Wu, Zhizheng and Bian, Jiang and Zhao, Sheng},
  booktitle={Advances in Neural Information Processing Systems},
  volume={36},
  year={2023}
}

@inproceedings{jia2024audioeditor,
  title={AudioEditor: A Training-Free Diffusion-Based Audio Editing Framework},
  author={Jia, Ye and Tai, Ying and Zhang, Jian and Wang, Chen and Li, Jianmin and Huang, Feiyue and Jin, Rong},
  booktitle={ICASSP 2025--2025 IEEE International Conference on Acoustics, Speech and Signal Processing (ICASSP)},
  year={2025},
  doi={10.1109/ICASSP49660.2025.10887821}
}

@article{liu2024seedvc,
  title={Zero-shot Voice Conversion with Diffusion Transformers},
  author={Liu, Songting},
  year={2024},
  journal={arXiv preprint arXiv:2411.09943},
  url={https://arxiv.org/abs/2411.09943}
}

@inproceedings{zhang2025vevo,
  title={Vevo: Controllable Zero-Shot Voice Imitation with Self-Supervised Disentanglement},
  author={Zhang, Xueyao and Zhang, Xiaohui and Peng, Kainan and Tang, Zhenyu and Manohar, Vimal and Liu, Yingru and Hwang, Jeff and Li, Dangna and Wang, Yuhao and Chan, Julian and Huang, Yuan and Wu, Zhizheng and Ma, Mingbo},
  booktitle={International Conference on Learning Representations (ICLR)},
  year={2025},
}

@inproceedings{kaneko2019cycleganvc,
  title={CycleGAN-VC2: Improved {CycleGAN}-Based Non-Parallel Voice Conversion},
  author={Kaneko, Takuhiro and Kameoka, Hirokazu},
  booktitle={ICASSP},
  year={2019}
}

@article{thiemann2013demand,
  title={The Diverse Environments Multi-Channel Acoustic Noise Database: A Database of Multichannel Environmental Noise Recordings},
  author={Thiemann, Joachim and Ito, Nobutaka and Vincent, Emmanuel},
  journal={Proceedings of Meetings on Acoustics},
  volume={19},
  number={1},
  pages={035081},
  year={2013}
}

@inproceedings{piczak2015esc50,
  title={{ESC-50}: Dataset for Environmental Sound Classification},
  author={Piczak, Karol J.},
  booktitle={Proceedings of the 23rd ACM International Conference on Multimedia},
  pages={1015--1018},
  year={2015}
}

@article{snyder2015musan,
  title={{MUSAN}: A Music, Speech, and Noise Corpus},
  author={Snyder, David and Chen, Guoguo and Povey, Daniel},
  journal={arXiv preprint arXiv:1510.08484},
  year={2015}
}

@inproceedings{wichern2019wham,
  title={{WHAM!}: Extending Speech Separation to Noisy Environments},
  author={Wichern, Gordon and Antognini, Joe and Flynn, Michael and Zhu, Licheng Richard and McQuinn, Emmett and Crow, Dwight and Manilow, Ethan and Le Roux, Jonathan},
  booktitle={Interspeech},
  pages={1368--1372},
  year={2019},
  doi={10.21437/Interspeech.2019-2821}
}

@article{varga1993noisex92,
  title={Assessment for Automatic Speech Recognition: {II}. {NOISEX}-92: A Database and an Experiment to Study the Effect of Additive Noise on Speech Recognition Systems},
  author={Varga, Andrew and Steeneken, H. J. M.},
  journal={Speech Communication},
  volume={12},
  number={3},
  pages={247--251},
  year={1993}
}

@article{fonseca2022fsd50k,
  title={{FSD50K}: An Open Dataset of Human-Labeled Sound Events},
  author={Fonseca, Eduardo and Favory, Xavier and Pons, Jordi and Font, Frederic and Serra, Xavier},
  journal={IEEE/ACM Transactions on Audio, Speech, and Language Processing},
  volume={30},
  pages={829--852},
  year={2022}
}

@inproceedings{reddy2020dns,
  title={The Interspeech 2020 Deep Noise Suppression Challenge: Datasets, Subjective Testing Framework, and Challenge Results},
  author={Reddy, Chandan K. A. and Dubey, Harish and Koishida, Kazuhito and Nair, Ashish and Gopal, K. and Cutler, Ross and Aichner, Robert and others},
  booktitle={Interspeech},
  pages={2492--2496},
  year={2020}
}

@inproceedings{ko2017dataaugmentation,
  title={A Study on Data Augmentation of Reverberant Speech for Robust Speech Recognition},
  author={Ko, Tom and Peddinti, Vijayaditya and Povey, Daniel and Seltzer, Michael L. and Khudanpur, Sanjeev},
  booktitle={ICASSP},
  pages={5220--5224},
  year={2017},
  doi={10.1109/ICASSP.2017.7953152}
}
\end{document}